\documentclass[aps,prl,twocolumn,superscriptaddress,nofootinbib,nobalancelastpage]{revtex4-2}
\usepackage{amsmath}
\usepackage{amssymb}
\usepackage{graphicx}
\usepackage{tikz}
\usetikzlibrary{decorations.markings,arrows.meta}
\tikzset{
  prop/.style={line width=0.8pt, decoration={markings, mark=at position #1 with {\arrow{Stealth[length=5pt,width=4.5pt]}}}, postaction={decorate}},
  prop/.default=0.55,
  lab/.style={font=\small},
  vx/.style={circle, fill, inner sep=1.3pt}
}
\begin{document}

\title{Turbulent condensation at a finite wavenumber}

\author{Miguel Salomon Kohen}
\author{Gregory Falkovich}
\affiliation{Weizmann Institute of Science, Rehovot, Israel}

\date[]{}

\begin{abstract}
We study the class of wave systems with a factorized amplitude of quartic interaction.
Assuming weak nonlinearity, we identify the cases where the leading correction to the weak-turbulence description is the frequency renormalization.
When such renormalization is negative, it may lead to a non-monotonic dependence of the frequency on the wavenumber.
We confirm that the wave kinetic equation with such frequency is mathematically well-posed,
despite a seemingly divergent phase-space measure.
We then show numerically that the renormalized spectrum exhibits the appearance of a condensate at a finite $k$.
\end{abstract}

\maketitle

\section*{Introduction}

\subsection*{Wave turbulence and the kinetic equation}

We consider systems with the Hamiltonian
\[
H=H_{2}+H_{int}=H_{2}+H_{3}+H_{4}+...
\]
\[
H_{2}=\sum_{p}\omega(p)|a_{p}|^{2}
\]
where $H_{2}$ describes free waves and each $H_{n}$, $n\geq3$, describes $n$-wave interactions.
For dispersion relations of the non-decay type (i.e., when simultaneous conservation of energy and momentum forbids resonant three-wave processes),
the three-wave term can be removed by a canonical transformation, which renormalizes the four-wave coupling~\cite{ZLF},
leaving $H_{4}$, the four-wave interaction term, as the leading nonlinearity.
\[
H=\sum_{p}\omega(p)|a_{p}|^{2}+\sum_{p_{1},p_{2},p_{3},p_{4}}\lambda_{1234}a_{1}^{*}a_{2}^{*}a_{3}a_{4}
\]
where momentum conservation, $\vec{p}_{1}+\vec{p}_{2}=\vec{p}_{3}+\vec{p}_{4}$, is implied in the sum.
The equations of motion are, as usual, $\dot{a}_{k}=-i\frac{\partial H}{\partial a_{k}^{*}}$.
Assuming spatial homogeneity, $\langle a_{\vec{k}}^{*}a_{\vec{k}'}\rangle=n_{k}\delta(\vec{k}-\vec{k}')$,
together with random phases and an infinitely large system, we obtain
\begin{multline*}
\frac{dn_{k}}{dt}=I_{k}(\{n_{k'}\})=4\pi\int d^{d}k_{2}\,d^{d}k_{3}\,d^{d}k_{4}\\
\times|T_{k234}|^{2}F_{k234}\,\delta^{d}(\vec{k}_{k2;34})\,\delta(\omega_{k2;34})
\end{multline*}
where $T_{k234}=2\lambda_{k234}$, with $\lambda$ symmetrized~\cite{RS2023},
$F_{k234}=n_{k}n_{2}n_{3}n_{4}(\frac{1}{n_{k}}+\frac{1}{n_{2}}-\frac{1}{n_{3}}-\frac{1}{n_{4}})$
and $\vec{k}_{k2;34}=\vec{k}+\vec{k}_{2}-\vec{k}_{3}-\vec{k}_{4}$, and similarly for $\omega_{k2;34}$.
Here $I_{k}$ is the collision integral (also written $\mathrm{St}_{k}$), the analog of the collision term of the Boltzmann equation;
for a spatially homogeneous state, the advective term of the full kinetic equation vanishes.

The kinetic equation conserves the wave action $N=\int n_{k}\,d^{d}k$ and the energy $E=\int\omega_{k}n_{k}\,d^{d}k$.
Besides the equilibrium Rayleigh--Jeans solutions $n_{k}=\Theta/(\omega_{k}+\mu)$,
it has stationary solutions that carry a constant flux of one of these invariants
through an inertial interval between forcing and dissipation, the Kolmogorov--Zakharov (KZ) spectra~\cite{ZLF}.
If $\omega_{k}\propto k^{\alpha}$ and the vertex is homogeneous of degree $m$,
$\lambda_{1234}\to\Lambda^{m}\lambda_{1234}$ under $k\to\Lambda k$,
they are power laws $n_{k}\propto k^{-x}$ with
\[
x_{E}=d+\frac{2m}{3},\qquad x_{N}=d+\frac{2m}{3}-\frac{\alpha}{3}
\]
for the energy and action cascades, respectively.
When $\omega$ grows with $k$, energy flows to small scales (direct cascade) and action to large scales (inverse cascade).
A KZ spectrum is realized only if it is local, that is, if the collision integral converges on it.
The kinetic description itself rests on weak nonlinearity: the nonlinear frequency shift must be small compared with $\omega_{k}$.
Corrections in powers of the four-wave coupling, whose dimensionless measure is the ratio of the nonlinear frequency shift to $\omega_{k}$,
are the subject of this work.

\subsection*{The Majda--McLaughlin--Tabak model}

The MMT vertex~\cite{MMT} is given by
\[
\lambda_{1234}=\lambda(k_{1}k_{2}k_{3}k_{4})^{\frac{\beta}{4}}
\]
with the dispersion relation $\omega(k)=k^{\alpha}$.
We will be interested in the case $\lambda<0,\beta<2\alpha$.
This vertex is chosen as the simplest possible vertex obeying the necessary symmetry conditions.
For $\alpha=2,\beta=0$, this is the nonlinear Schr\"odinger equation,
and for $\alpha=\frac{1}{2},\beta=3$, this resembles deep-water gravity waves.
The vertex has degree $m=\beta$, so $x_{E}=d+\frac{2\beta}{3}$ and $x_{N}=d+\frac{2\beta}{3}-\frac{\alpha}{3}$;
for $\beta=2$, $\alpha=2$, and $d=3$, these are $13/3$ and $11/3$.

\section*{One-loop renormalization}

A recent series of results~\cite{RS2023,RS2024,RSSS2024,RF2024,HR2025} based on the Martin--Siggia--Rose formalism~\cite{MSR} allows for the systematic calculation of higher-order corrections to the WKE in powers of the interaction vertex.
For completeness, a brief description of these methods is given in Appendix~\ref{app:msr}.

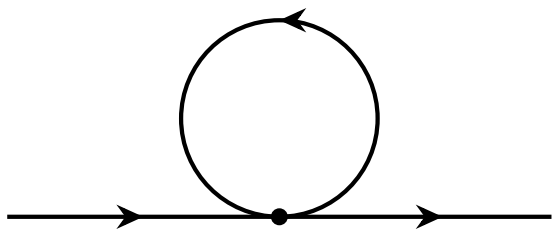
\begin{figure}[b]
\centering
\begin{tikzpicture}
  \draw[prop=0.5, line width=0.8pt] (-1.8,0) -- (0,0);
  \draw[prop=0.6] (0,0) -- (1.8,0);
  \draw[prop=0.5] (0,0) arc[start angle=-90, end angle=270, radius=0.65];
  \fill (0,0) circle (1.6pt);
\end{tikzpicture}
\caption{One-loop correction to the propagator, which gives the frequency shift $\delta\omega_{k}$.}
\label{fig:tadpole}
\end{figure}

We calculated the one-loop corrections contributing to both frequency and vertex renormalization.
The frequency correction comes from the one-loop diagram of Fig.~\ref{fig:tadpole},
a single four-point vertex with two of its legs contracted, which gives~\cite{RS2023}
\[
\delta\omega_{k}=4\sum_{q}\lambda_{kqkq}n_{q}.
\]
For the MMT vertex with $\beta=2$, $\lambda_{kqkq}=\lambda kq$, so this correction is linear in $k$.

We found that all of these corrections converge, except for the UV limit of $\delta\omega$.
That allows for a simplified application of this new technique.
Disregarding the convergent contributions as subleading,
we obtain $\tilde{T}=T$, $\tilde{\omega}=ak^{2}-bk$ ($a=1$ for $\alpha=2$), with $b=4|\lambda|M$, $M=\int q\,n_{q}\,d^{d}q$.
This renormalized dispersion relation is UV-sensitive:
on the inverse-cascade spectrum $n_{k}=Ak^{-11/3}$ below the pump, $M=12\pi Ak_{p}^{1/3}$, so $b\propto k_{p}^{1/3}$ grows with the pumping scale,
violating the basic assumption of scale invariance supporting the inertial-range hypothesis.
It is also remarkable that this dispersion relation is non-monotonic.
We study the effect of this correction on the Kolmogorov--Zakharov spectra predicted by standard wave turbulence theory.

\section*{Spectrum of the renormalized equation}

\subsection*{Well-posedness and Van Hove singularities}

Van Hove~\cite{VanHove} showed that critical points of the dispersion relation,
$\vec{k}$ such that $\nabla\omega(\vec{k})=0$,
produce singularities in the density of states.
Similar complications arise in the WKE.
We write the resonant quartets as $\vec{k}+\vec{l}=\vec{p}+\vec{q}$,
where $\vec{l},\vec{p},\vec{q}$ are $\vec{k}_{2},\vec{k}_{3},\vec{k}_{4}$ of the kinetic equation,
and eliminate $\vec{l}=\vec{p}+\vec{q}-\vec{k}$,
so that the collision integral at $\vec{k}$ runs over $(\vec{p},\vec{q})$,
with the frequency mismatch $\Omega_{k}=\tilde{\omega}_{k}+\tilde{\omega}_{l}-\tilde{\omega}_{p}-\tilde{\omega}_{q}$.
By the coarea formula, $\int\delta(\Omega(x))dx=\int_{\Omega(x)=0}\frac{dS}{|\nabla\Omega|}$.
The gradient of $\tilde{\omega}$ vanishes on the sphere $|\vec{k}|=k_{*}=\frac{b}{2a}$,
which typically lies in the inertial interval,
so $\nabla\Omega$ vanishes, in particular, when $\vec{p},\vec{q},\vec{l}$ all lie on it,
and the well-posedness of the WKE can no longer be taken for granted.
We show that the phase-space measure nevertheless remains locally finite,
that is, finite on every bounded region of $(\vec{p},\vec{q})$, following the analysis of~\cite{ShiEyink}.
Since a constant added to $\tilde{\omega}$ cancels in $\Omega$, we measure frequencies from the minimum,
\[
\tilde{\omega}_{k}=a\rho_{k}^{2},\qquad\rho_{k}=|\vec{k}|-k_{*},
\]
so that $\Omega_{k}=a(\rho_{k}^{2}+\rho_{l}^{2}-\rho_{p}^{2}-\rho_{q}^{2})$,
and the group velocity is $\vec{v}(\vec{x})=\nabla\tilde{\omega}=2a\rho_{x}\hat{x}$.

Consider a critical point of $\Omega$ in $(\vec{p},\vec{q})$ space.
Since $\nabla_{\vec{p}}\Omega=\vec{v}(\vec{l})-\vec{v}(\vec{p})$ and $\nabla_{\vec{q}}\Omega=\vec{v}(\vec{l})-\vec{v}(\vec{q})$,
the critical points obey $\vec{v}(\vec{p})=\vec{v}(\vec{l})=\vec{v}(\vec{q})$.
The Hessian of $\Omega$ is
\begin{equation}
\nabla\otimes\nabla\Omega=\begin{bmatrix}H(\vec{l})-H(\vec{p}) & H(\vec{l})\\
H(\vec{l}) & H(\vec{l})-H(\vec{q})
\end{bmatrix},\quad H=\nabla\otimes\nabla\tilde{\omega},\label{eq:1}
\end{equation}
where the gradients are in $(\vec{p},\vec{q})$ space, of dimension $D=2d$.
If, at a given critical point, this Hessian has no zero eigenvalues,
then the Morse lemma allows us to locally find a set of coordinates such that $\Omega=|\vec{z}_{+}|^{2}-|\vec{z}_{-}|^{2}$,
where $\vec{z}_{\pm}\in\mathbb{R}^{D_{\pm}}$ and $D_{\pm}$ is the number of positive (negative) eigenvalues.
It then follows that
\begin{multline*}
J=\int_{|\vec{z}_{\pm}|<r_{0}}\delta(|\vec{z}_{+}|^{2}-|\vec{z}_{-}|^{2})d^{D_{+}}z_{+}d^{D_{-}}z_{-}\\
\sim\int_{0}^{r_{0}}r^{D-3}dr,
\end{multline*}
so the measure is finite for $D>2$.
If the critical points form a manifold of dimension $D_{c}$,
and if $\Omega$ is non-degenerate in the $D'=D-D_{c}$ directions across it (which has to be checked),
the same calculation works in the transverse variables, and the measure is finite for $D'>2$.

\paragraph*{Away from the shell.}
If $|\vec{k}|\neq k_{*}$, a critical point needs a common velocity $\vec{V}=\vec{v}(\vec{p})=\vec{v}(\vec{q})=\vec{v}(\vec{l})$.
For $\vec{V}=0$, the vectors $\vec{p},\vec{q},\vec{l}$ lie on the sphere and $\Omega_{k}=a\rho_{k}^{2}\neq0$,
so the point is not on the resonant surface.
For $\vec{V}\neq0$, at most two wave vectors have velocity $\vec{V}$\footnote{$\vec{v}(\vec{x})=\vec{v}(\vec{y})$ with $\vec{y}\neq\vec{x}$
requires $\hat{y}=-\hat{x}$ and $\rho_{y}=-\rho_{x}$, that is, $\vec{y}=(|\vec{x}|-2k_{*})\hat{x}$, which exists for $0<|\vec{x}|<2k_{*}$.
The combinations with $\vec{p}=\vec{q}\neq\vec{l}$ give $\Omega_{k}=4ak_{*}(k_{*}\pm|\rho_{l}|)\neq0$.},
and the critical points on $\{\Omega_{k}=0\}$ are $(\vec{p},\vec{q},\vec{l})=(\vec{k},\vec{k},\vec{k})$
and, for $0<|\vec{k}|<2k_{*}$, $(\vec{k},\vec{k}',\vec{k}')$ and $(\vec{k}',\vec{k},\vec{k}')$,
where $\vec{k}'=(|\vec{k}|-2k_{*})\hat{k}$ is the only $\vec{k}'\neq\vec{k}$ with $\vec{v}(\vec{k}')=\vec{v}(\vec{k})$.
At each of these points, the Hessian, Eq.~(\ref{eq:1}), is non-degenerate with $D_{\pm}=d$.
Then, $D=2d>2$ for $d\geq2$, and the phase-space measure converges.

\paragraph*{On the shell.}
If $|\vec{k}|=k_{*}$, then $\rho_{k}=0$, so that $\Omega_{k}=a(\rho_{l}^{2}-\rho_{p}^{2}-\rho_{q}^{2})$,
and the critical set on $\{\Omega_{k}=0\}$ is
\[
\mathcal{C}=\{(\vec{p},\vec{q}):\vec{p},\vec{q},\vec{l}\in\Sigma_{*}\},\quad\vec{l}=\vec{p}+\vec{q}-\vec{k},
\]
where $\Sigma_{*}=\{\vec{x}:|\vec{x}|=k_{*}\}$ is the sphere of radius $k_{*}$.
The dimension of this set is $D_{c}=2d-3$:
$(\vec{p},\vec{q})$ has dimension $2d$, $\vec{p},\vec{q}\in\Sigma_{*}$ are two constraints,
and $\vec{l}\in\Sigma_{*}$ is another constraint in $(\vec{p},\vec{q})$.
At generic points, where $\vec{p},\vec{q},\vec{l}$ are not collinear,
the normals of the three constraints in $(\vec{p},\vec{q})$ space,
$\nabla\rho_{p}=(\hat{p},0)$, $\nabla\rho_{q}=(0,\hat{q})$ and $\nabla\rho_{l}=(\hat{l},\hat{l})$, are linearly independent.
It follows that $\rho_{p},\rho_{q},\rho_{l}$ are coordinates across $\mathcal{C}$,
and $\Omega_{k}$ is already of Morse form in them (a non-degenerate quadratic form in the transverse coordinates).
Thus, $D'=2d-D_{c}=3$ and the measure is finite for $d\geq2$.
The four vectors of the resonant quartet may be collinear only at
$(\vec{p},\vec{q},\vec{l})=(\vec{k},\vec{k},\vec{k}),(\vec{k},-\vec{k},-\vec{k}),(-\vec{k},\vec{k},-\vec{k})$.
There, the three normals span only two directions; the Hessian has rank 2 and corank $2d-2=D_{c}+1$,
so one transverse direction is degenerate.
The Morse lemma cannot be applied here, and a different argument is needed.

We integrate over a ball around a collinear point, here $(\vec{k},\vec{k},\vec{k})$; the other two are treated in the same way.
Expanding $\vec{p}=\vec{k}+\vec{x},\vec{q}=\vec{k}+\vec{y}$,
denoting $u=\hat{k}\cdot\vec{x},w=\hat{k}\cdot\vec{y}$,
$\vec{\xi},\vec{\eta}$ the components of $\vec{x},\vec{y}$ perpendicular to $\hat{k}$,
and $\mathcal{N}=|u|^{\frac{1}{2}}+|w|^{\frac{1}{2}}+|\vec{\xi}|+|\vec{\eta}|$,
we obtain to leading order near the collinear point
\begin{gather*}
\rho_{p}=u+\frac{|\vec{\xi}|^{2}}{2k_{*}},\quad\rho_{q}=w+\frac{|\vec{\eta}|^{2}}{2k_{*}},\\
\rho_{l}=u+w+\frac{|\vec{\xi}+\vec{\eta}|^{2}}{2k_{*}}.
\end{gather*}
If $u,w$ are scaled by $\epsilon^{2}$ and $\vec{\xi},\vec{\eta}$ by $\epsilon$, the $\rho$'s scale by $\epsilon^{2}$ and $\Omega_{k}$ by $\epsilon^{4}$,
while $\mathcal{N}\rightarrow\epsilon\mathcal{N}$ and $dV=du\,dw\,d^{d-1}\xi\,d^{d-1}\eta\rightarrow\epsilon^{2d+2}dV$.
The measure of the shell $S_{\epsilon}=\{\epsilon<\mathcal{N}<\epsilon+d\epsilon\}$ is then
\begin{gather*}
\int_{S_{\epsilon}}\delta(\Omega_{k})dV=\epsilon^{2d-2}g\frac{d\epsilon}{\epsilon},\\
g\,d\epsilon'=\int_{1<\mathcal{N}<1+d\epsilon'}\delta(\Omega_{k})dV,
\end{gather*}
so that in the ball $\mathcal{N}<r_{0}$
\[
\int_{\mathcal{N}<r_{0}}\delta(\Omega_{k})dV=g\int_{0}^{r_{0}}\epsilon^{2d-3}d\epsilon=\frac{g\,r_{0}^{2d-2}}{2d-2},
\]
and the measure converges for $d\geq2$.
We have used the fact that $g$ is finite.
To leading order, the normals of $\rho_{p},\rho_{q},\rho_{l}$ are dependent only at $\vec{\xi}=\vec{\eta}=0$,
where $\Omega_{k}=2a\,uw$, whose gradient $2a(w,u)$ vanishes only at $u=w=0$, that is, at the collinear point itself, $\mathcal{N}=0$.
The critical points of $\Omega_{k}$ on $\mathcal{N}=1$ are therefore generic points, where convergence has already been shown.

\subsection*{Numerical results}

\begin{figure}[t]
\centering
\includegraphics[width=\columnwidth]{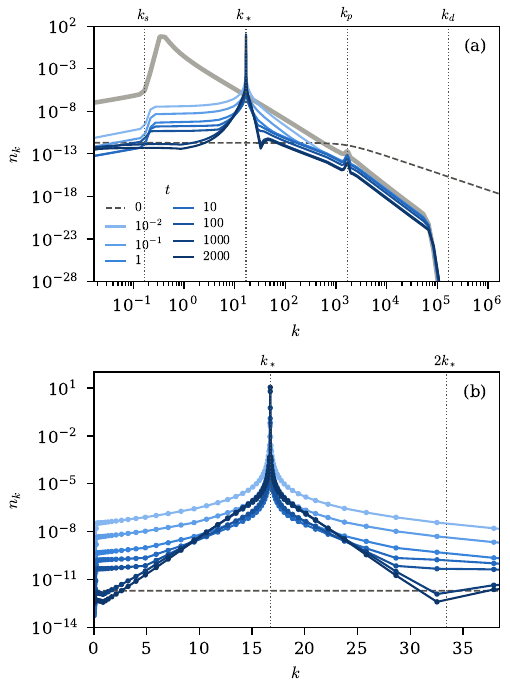}
\caption{Spectrum of the renormalized MMT equation, $\tilde{\omega}=k^{2}-bk$ with $b=33.44$ ($k_{*}=16.7$),
from a thermal start (dashed), at the times shown.
(a) The whole grid, with the sinks centered on $k_{s}$ and $k_{d}$ and the pump at $k_{p}$;
the gray line is the steady spectrum of the bare equation, $\omega=k^{2}$, with the same pump and sinks ($t=100$).
(b) Zoom on the condensate at $k_{*}$, linear in $k$; the dots are the grid points,
and the dotted line marks $2k_{*}$, where $\tilde{\omega}=0$.}
\label{fig:condensate}
\end{figure}

To probe the shape of the renormalized spectrum, we turn to numerics.
We use an implicit Euler solver described at length in Appendix~\ref{app:num}.
The main feature observed is the formation of a peak at $k_{*}$, shown in Fig.~\ref{fig:condensate} for a run from a thermal start.
The action collects at $k_{*}$: the grid point at $k_{*}$ holds $95\%$ of $N$ at $t=0.1$ and $99.98\%$ at $t=2000$.
Between $k_{*}$ and the pump, the action flux is constant, $\Pi_{N}=-0.9995\,Q$, and no flux passes below $k_{*}$.
Here $Q$ and $P$ are the rates at which the pump injects action and energy,
and $\Pi_{N}(k)$, $\Pi_{E}(k)$ are the fluxes of action and energy through $k$, positive toward large $k$.

In this run, the UV sink takes all the energy and about $5\times10^{-4}$ of the action, and the IR sink about $10^{-8}$ of the action;
the rest, $0.9995\,Q$, accumulates in the condensate, whose content grows linearly in time.
The condensate is caused by the frequency shift, not by the placement of the pump and sinks:
with the same pump and sinks, the same number of grid points per decade (without the refinement around $k_{*}$),
and the bare dispersion $\omega=k^{2}$,
the spectrum reaches a steady state (gray line in Fig.~\ref{fig:condensate}a, $N=3.18$),
in which the IR sink absorbs $99.94\%$ of the injected action.
Nor is it specific to this value of $b$:
evaluating $M$ on the inverse-cascade spectrum $n_{k}\propto k^{-11/3}$ of a bare run with the pump at $k_{p}=10^{3}$, cut at the pump,
gives $b=14.05$ and $k_{*}=7.03$, and a run with these values, the same pump, and the sinks at $k_{*}/100$ and $10^{5}$,
gives the same picture, with $99.98\%$ of $N$ on the $k_{*}$ grid point at $t=2000$, $N$ growing at $0.9995\,Q$,
$\Pi_{N}=-0.9995\,Q$ between $k_{*}$ and the pump, and no flux below $k_{*}$.

\begin{figure}[t]
\centering
\includegraphics[width=\columnwidth]{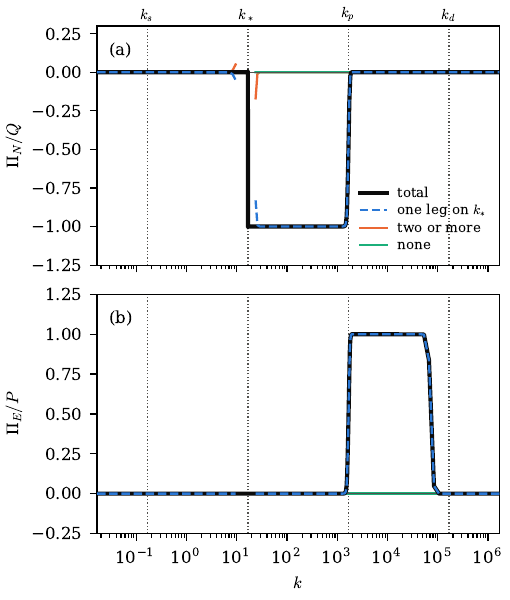}
\caption{Fluxes of action (a) and energy (b) at $t=2000$ in the run of Fig.~\ref{fig:condensate},
in total and split by the number of legs of each quartet in the condensate cell (between the two grid points next to $k_{*}$).
Between $0.6k_{*}$ and $1.4k_{*}$, the parts are large and nearly cancel, and are not drawn.}
\label{fig:fluxclasses}
\end{figure}

The transfer is mediated by the condensate.
In the run of Fig.~\ref{fig:condensate}, between $2k_{*}$ and the pump,
quartets with exactly one leg in the condensate cell carry $98.6$--$98.9\%$ of the action flux at $t=1$ and all but $0.03\%$ of it at $t=2000$,
and likewise the energy flux above the pump ($96.8$--$98.3\%$ at $t=1$, all but $0.03\%$ at $t=2000$);
the rest is carried by quartets with no leg in it, and, closer to $k_{*}$, quartets with two or more legs also contribute
(Fig.~\ref{fig:fluxclasses}).
With one leg on the condensate, these quartets act as an effective three-wave interaction among the remaining waves.

Once the condensate holds most of the action, the kinetic equation is no longer valid:
below $k_{*}$, the gross collision rate per mode, $G_{k}/n_{k}$, exceeds the frequency spread $k|\tilde{\omega}'_{k}|=2ak|k-k_{*}|$
by factors of $10^{2}$ to $10^{5}$ already at $t=1$ and of $7\times10^{6}$ to $2\times10^{9}$ at $t=2000$, in both runs.
The runs therefore show that the condensate forms; its later evolution, including the late-time fluxes of Fig.~\ref{fig:fluxclasses},
lies outside the kinetic description.

The code was benchmarked against a variety of known cases, reproducing the expected results (Appendix~\ref{app:num}).

\section*{Conclusions}

We have found that accounting for one-loop corrections to the wave kinetic equation leads to the prediction of a condensate forming at finite $k$.
This is the first time the correction to the Kolmogorov--Zakharov spectrum of weak wave turbulence has been analyzed to next-to-leading order in the coupling,
and the formation of a condensate at finite wavenumber has been shown to follow.

\begin{acknowledgments}
Claude (Anthropic), an AI model, was used in the development of the numerical code
and helped with the finiteness argument for the phase-space measure.
\end{acknowledgments}

\appendix
\setcounter{secnumdepth}{1}

\section{Numerical method}
\label{app:num}

The code solves, in $d=3$ and for isotropic $n$,
\[
\dot{n}_{k}-I_{k}-f_{k}+\gamma_{k}n_{k}=0
\]
by the linearly implicit Euler method with step doubling.
A Gaussian pump $f_{k}\propto e^{-\frac{(k-k_{p})^{2}}{2\sigma_{p}^{2}}}$, with $\sigma_{p}=0.05k_{p}$,
normalized to inject one unit of wave action per unit time, is placed at $k_{p}$, while the sinks
\[
\gamma_{k}=\frac{\nu_{s}}{2}\Big[1-\tanh\frac{\ln(k/k_{s})}{w}\Big]+\frac{\nu_{d}}{2}\Big[1+\tanh\frac{\ln(k/k_{d})}{w}\Big],
\]
with $w=0.1$, $\nu_{s}=10^{6}$ and $\nu_{d}=10^{11}$, are centered on $k_{s}$ and $k_{d}$, where each is at half strength.
They decay as $(k/k_{s})^{-2/w}$ above $k_{s}$ and $(k/k_{d})^{2/w}$ below $k_{d}$, so the IR rate is $1$ at $k\approx2k_{s}$
and the UV rate is $1$ at $k\approx0.3k_{d}$.
We take $\lambda=-1/2$ (so that $|T_{k234}|^{2}=kk_{2}k_{3}k_{4}$), $a=1$ and $b=4|\lambda|M=33.44$, with $M=16.72$ from the steady state of the bare equation with the pump at $k_{p}=10^{3}$ and the sinks at $k_{s}=8$ and $k_{d}=10^{4}$,
so that $k_{*}=b/2a=16.7$, and place $k_{s}=0.167$, $k_{*}$, $k_{p}=1.67\times10^{3}$ and $k_{d}=1.67\times10^{5}$
two decades apart, on a grid from $k_{s}/10$ to $10k_{d}$.
A grid point is placed at each integer value of $\int\chi\,dk$, counted from $k_{*}$, with
\[
\begin{aligned}
\chi_{k}={} & A_{s}\Big[\frac{1}{\sqrt{(k-k_{*})^{2}+\delta^{2}}}-\frac{1}{\sqrt{(k-k_{*})^{2}+k_{*}^{2}}}\Big]\\
 & +\frac{B_{k}}{k}+\frac{n_{p}}{2\sqrt{2\pi}\,\sigma_{p}}e^{-\frac{(k-k_{p})^{2}}{8\sigma_{p}^{2}}}
\end{aligned}
\]
Here $A_{s}$ and $B_{k}$ are the numbers of points per decade of $|k-k_{*}|$ and of $k$ (10 each) divided by $\ln10$,
$\delta=10^{-2}k_{*}$, and $n_{p}=12$ extra points sit across the pump; the second term in the bracket cuts the refinement
off beyond $|k-k_{*}|\approx k_{*}$ (132 points in all).
This was chosen such that there is a minimum number of points per decade, both in $k$ and in $|k-k_{*}|$,
where $k_{*}$ represents the position of the condensate.
The parameter $\delta$ sets the smallest spacing, $2\times10^{-3}k_{*}$.
The point $k_{*}$ is itself a grid point: in a cell containing the minimum of $\tilde{\omega}$, a leg whose $\tilde{\omega}$
is below the values at both ends cannot be split with positive weights (see below), and energy would not be conserved.

The resonance conditions are solved exactly,
so there is no broadening of the delta functions (and thus no arbitrary broadening parameter).
Since $n$ is isotropic, the directions are integrated out once.
For fixed moduli, two variables remain: $u=|\mathbf{k}+\mathbf{k}_{1}|$, whose range is set by the triangle conditions,
and the twist $\psi$ of the plane of $(\mathbf{k}_{2},\mathbf{k}_{3})$ about $\mathbf{k}+\mathbf{k}_{1}$.
For the MMT vertex, $|T|^{2}$ depends on neither, and the integral over them is exact.
This means that, numerically speaking, we are dealing with a $1D$ space representing k-space magnitudes.

We build resonant quartets as follows: we pick $k$ and $k_{1}$ on the grid.
For $\tilde{\omega}=ak^{2}-bk$, energy conservation then puts $(k_{2},k_{3})$ on the circle
$(k_{2}-k_{*})^{2}+(k_{3}-k_{*})^{2}=R^{2}$, along which the Jacobian of the frequency delta is the constant $1/2a$,
so the caustic of $\tilde{\omega}'=0$ at $k_{*}$ does not appear.
The circle is sampled by Gauss points on panels cut at every grid line it crosses, so every cell it passes through is sampled.
The legs $k_{2,3}$ usually lie between grid points, and $n_{2,3}$ are interpolated between the two grid points that bracket them,
linearly in $\ln n$ against $\ln k$, which is exact for power-law spectra.
The weight of each quartet does not depend on $n$, so the list (about $10^{7}$ quartets) is computed once and stored.
Furthermore, the rate of every resonant quartet is written on all four of its legs, with the signs of the incoming and outgoing wave vectors,
and each off-grid leg is split between its two neighboring grid points with weights linear in $\tilde{\omega}$.
Then $\sum_{k}\mu_{k}I_{k}=0$ and $\sum_{k}\mu_{k}\tilde{\omega}_{k}I_{k}=0$ hold in exact arithmetic for any spectrum,
where $\mu_{k}=\int\phi_{k}\,4\pi k^{2}dk$ and $\phi_{k}$ is the hat function of grid point $k$, linear in $\tilde{\omega}$ on each cell.
So $N=\sum_{k}\mu_{k}n_{k}$ and $E=\sum_{k}\mu_{k}\tilde{\omega}_{k}n_{k}$ are conserved by the collisions.

The weights are fixed and the integrand is cubic in the four leg values, two of which are log-log interpolations of nodal values,
so the Jacobian $J$ of the collision integral is computed analytically, with no finite differences.
Each step solves $(1-hA)\Delta n=h\,\dot{n}$ with $A=J-\mathrm{diag}(\gamma)$.
A linear mode decaying at rate $\lambda$ is multiplied by $1/(1+h\lambda)$ for any $h$,
so the stiff modes of the sinks and of the condensate are damped in one step.
One full step and two half steps are taken, and the two half steps are kept.
The step is accepted when they differ from the full step by less than $10^{-3}\max(n_{k},10^{-8}\max n)$ at every grid point
where both sink rates are below $1\%$ of their maxima ($0.21<k<1.33\times10^{5}$);
a step that makes some $n_{k}$ non-positive is rejected.
Near $k_{*}$, the collision integral is a small difference of large sums, and rounding errors make the budgets drift.
After each solve, a correction proportional to the gross collision rate, $G_{k}(\alpha+\beta\tilde{\omega}_{k})$,
restores the action and energy budgets to within rounding error.

Benchmarks: for $\omega=k^{2}$ and pure power laws $n=k^{-x}$, the discrete collision integral at $k=16.7$ and $1.67\times10^{4}$
vanishes at $x=0$ and $2$ (Rayleigh--Jeans), and at $x=3.60$--$3.67$ and $4.50$--$4.52$, compared with $11/3$ and $13/3$;
the second differs from $13/3$ because the energy-cascade spectrum is non-local for this vertex.
With $\tilde{\omega}=k^{2}-bk$ on the grid of Fig.~\ref{fig:condensate},
Rayleigh--Jeans states $n_{k}=\Theta/(\tilde{\omega}_{k}+\mu)$, with $\tilde{\omega}_{k}+\mu>0$ everywhere,
are stationary to within $10^{-8}$ of the gross collision rate.

\begin{figure*}
\includegraphics[width=\textwidth]{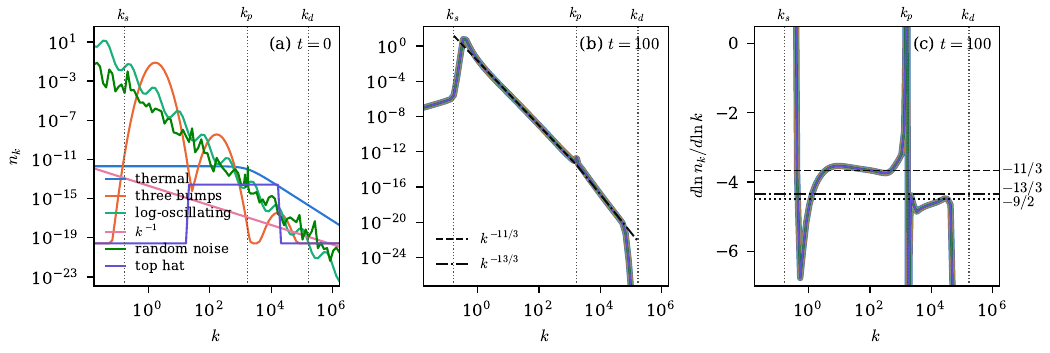}
\caption{Bare MMT equation ($\beta=2$, $\alpha=2$, $d=3$) from six initial spectra.
(a) The initial spectra.
(b) The spectra at $t=100$, which coincide; the lines show $k^{-11/3}$ and $k^{-13/3}$.
(c) The local slope at $t=100$, with lines at $-11/3$, $-13/3$ and $-9/2$; the zeros of the discrete collision integral are at $3.60$--$3.67$ and $4.50$--$4.52$.}
\label{fig:kz}
\end{figure*}

Starting from six different initial spectra, the bare MMT equation reaches the same steady state, to within $10^{-9}$ in $\ln n$ at every grid point
(Fig.~\ref{fig:kz}): its local slope is close to $-11/3$ below the pump and tends to $-9/2$ above it.

\section{Martin--Siggia--Rose formalism and one-loop corrections}
\label{app:msr}

\subsection*{Path-integral formulation}

There are many different expositions of the topic,
varying slightly both in presentation and in essence~\cite{MSR,RS2023,RS2024,RSSS2024,HR2025}.
All of these yield equivalent results,
and in the following, we closely follow~\cite{RS2023},
which we consider particularly clear.

The starting point is
\[
H=\sum_{p}\omega(p)|a_{p}|^{2}+\sum_{p_{1},p_{2},p_{3},p_{4}}\lambda_{1234}a_{1}^{*}a_{2}^{*}a_{3}a_{4}
\]
With forcing and dissipation added, the equations of motion become
\[
\dot{a}_{k}=-i\frac{\partial H}{\partial a_{k}^{*}}+f_{k}(t)-\gamma_{k}a_{k}
\]
where we take the forcing to be stochastic, with the distribution
\begin{gather*}
P[f]\sim e^{-\sum_{k}\frac{|f_{k}(t)|^{2}}{F_{k}}},\\
\langle f_{k}(t)f_{k'}(t')\rangle=F_{k}\delta(k-k')\delta(t-t')
\end{gather*}
It follows that the expectation value of an operator (an insertion of a string of ladder operators) is given by averaging over an ensemble of forcing functions:
\[
\langle\mathcal{O}(a)\rangle=\int\mathcal{D}f\mathcal{D}f^{*}P[f]\mathcal{O}(a)
\]
where the $\{a_{k}\}$ obey the equations of motion, which we write as $E_{f}=0$,
with $E_{f}=\dot{a}_{k}+i\frac{\partial H}{\partial a_{k}^{*}}-f_{k}(t)+\gamma_{k}a_{k}$.
We impose this constraint explicitly by means of two delta functions,
since $E_{f}$ is a complex variable,
\begin{multline*}
\langle\mathcal{O}(a)\rangle=\int\mathcal{D}a\mathcal{D}a^{\dag}\mathcal{D}f\mathcal{D}f^{*}P[f]\mathcal{O}(a)\\
\times\delta(\Re(E_{f}))\delta(\Im(E_{f}))
\end{multline*}
where we have used the fact that the Jacobian of the transformation is 1~\cite{RS2023}.
We subsequently rewrite the delta functions as a path integral over an auxiliary field,
\begin{multline*}
\langle\mathcal{O}(a)\rangle=\int\mathcal{D}\eta\mathcal{D}\eta^{*}\mathcal{D}a\mathcal{D}a^{\dag}\mathcal{D}f\mathcal{D}f^{*}P[f]\mathcal{O}(a)\\
\times e^{i\int dt\sum_{k}(\eta_{k}(t)E_{f}^{*}+\eta_{k}^{*}(t)E_{f})}
\end{multline*}
Substituting $P[f]$ and performing the Gaussian integrals over $f$ and $\eta$, we obtain
\[
\langle\mathcal{O}(a)\rangle=\int\mathcal{D}a\mathcal{D}a^{\dag}\mathcal{O}(a)e^{-\int dt\,L},\quad L=\sum\frac{|E_{f=0}|^{2}}{F_{k}}
\]
or, equivalently,
\[
\langle\mathcal{O}(a)\rangle=\int\mathcal{D}a\mathcal{D}a^{\dag}\mathcal{O}(a)e^{-\int dt\,(L_{\text{free}}+L_{\mathcal{O}(\lambda)}+L_{\mathcal{O}(\lambda^{2})})}
\]
with
\[
L_{\text{free}}=\sum\frac{|\mathbb{D}a_{k}|^{2}}{F_{k}},\quad\mathbb{D}a_{k}=\dot{a}_{k}+(i\omega_{k}+\gamma_{k})a_{k}
\]
The terms $L_{\mathcal{O}(\lambda)}\text{, }L_{\mathcal{O}(\lambda^{2})}$ come from expanding the $|.|^{2}$.
We now see that the classical Hamiltonian dynamics,
when subjected to stochastic forcing,
become equivalent to a QFT with an appropriate Lagrangian.

\subsection*{Frequency renormalization}

The one-loop correction to the propagator $D_{p_{1},\omega_{1}}$ is given by the diagram of Fig.~\ref{fig:tadpole}.
The calculation can be shown to give~\cite{RS2023}
\[
\delta\omega_{k}=4\sum_{q}\lambda_{kqkq}n_{q}
\]
\subsection*{Vertex renormalization}

The corrections to the four-point vertex come from a six-point vertex with two contracted legs
and from two four-point vertices with legs contracted between them.
\begin{center}
\resizebox{\columnwidth}{!}{\begin{tikzpicture}
\begin{scope}[shift={(0,0)}]
  \coordinate (T) at (0,0.55); \coordinate (B) at (0,-0.55);
  \draw[prop] (T) -- (-1,1.55) node[lab, above left=-1pt] {1};
  \draw[prop] (T) -- (1,1.55) node[lab, above right=-1pt] {2};
  \draw[prop] (-1,-1.55) node[lab, below left=-1pt] {3} -- (B);
  \draw[prop] (1,-1.55) node[lab, below right=-1pt] {4} -- (B);
  \draw[prop=0.55] (B) to[out=150, in=210] node[lab, left=1pt] {6} (T);
  \draw[prop=0.55] (B) to[out=30, in=-30] node[lab, right=1pt] {5} (T);
  \node[vx] at (T) {}; \node[vx] at (B) {};
  \node[font=\bfseries\small] at (0,-2.15) {(a)};
\end{scope}
\begin{scope}[shift={(3.6,0)}]
  \coordinate (L) at (-0.6,0); \coordinate (R) at (0.6,0);
  \draw[prop] (L) -- (-1.6,1.0) node[lab, above left=-1pt] {1};
  \draw[prop] (-1.6,-1.0) node[lab, below left=-1pt] {3} -- (L);
  \draw[prop] (R) -- (1.6,1.0) node[lab, above right=-1pt] {2};
  \draw[prop] (1.6,-1.0) node[lab, below right=-1pt] {4} -- (R);
  \draw[prop=0.55] (R) to[out=120, in=60] node[lab, above=1pt] {5} (L);
  \draw[prop=0.55] (L) to[out=-60, in=-120] node[lab, below=1pt] {6} (R);
  \node[vx] at (L) {}; \node[vx] at (R) {};
  \node[font=\bfseries\small] at (0,-2.15) {(b)};
\end{scope}
\begin{scope}[shift={(7.4,0)}]
  \coordinate (L) at (-0.6,1.0); \coordinate (R) at (0.6,1.0);
  \draw[prop] (L) -- (-1.2,1.75) node[lab, above left=-1pt] {1};
  \draw[prop] (R) -- (1.2,1.75) node[lab, above right=-1pt] {2};
  \draw[prop=0.3] (1.45,-1.45) node[lab, below right=-1pt] {4} -- (L);
  \draw[white, line width=4pt] (-1.45,-1.45) -- (R);
  \draw[prop=0.3] (-1.45,-1.45) node[lab, below left=-1pt] {3} -- (R);
  \draw[prop=0.55] (R) to[out=125, in=55] node[lab, above=1pt] {5} (L);
  \draw[prop=0.55] (L) to[out=-35, in=-145] node[lab, below=0pt] {6} (R);
  \node[vx] at (L) {}; \node[vx] at (R) {};
  \node[font=\bfseries\small] at (0,-2.15) {(c)};
\end{scope}
\begin{scope}[shift={(3.6,-4.4)}]
  \coordinate (V) at (0,0);
  \draw[prop] (V) -- (-1.05,1.05) node[lab, above left=-1pt] {1};
  \draw[prop] (V) -- (1.05,1.05) node[lab, above right=-1pt] {2};
  \draw[prop] (-1.05,-1.05) node[lab, below left=-1pt] {3} -- (V);
  \draw[prop] (1.05,-1.05) node[lab, below right=-1pt] {4} -- (V);
  \draw[prop=0.5] (V) .. controls (0.55,0.42) and (1.35,0.36) .. (1.45,0);
  \draw[prop=0.5] (1.45,0) .. controls (1.35,-0.36) and (0.55,-0.42) .. (V);
  \node[vx] at (V) {};
  \node[font=\bfseries\small] at (0,-1.75) {(d)};
\end{scope}
\end{tikzpicture}
}
\end{center}

These can be shown to give~\cite{RF2024}
\[
L=L_{a}+L_{b}
\]
\begin{gather*}
L_{a}=4\sum_{p_{5},p_{6}}(n_{5}+n_{6})\frac{\lambda_{k256}\lambda_{5634}}{\lambda_{k234}\omega_{k2;56}},\\
L_{b}=16\sum_{p_{5},p_{6}}(n_{6}-n_{5})\frac{\lambda_{k635}\lambda_{2546}}{\lambda_{k234}\omega_{46;25}}
\end{gather*}

\end{document}